\documentclass[journal]{IEEEtran}

\usepackage[utf8]{inputenc}
\usepackage[T1]{fontenc}
\usepackage{cite}
\usepackage{amsmath,amssymb,amsfonts}
\usepackage{graphicx}
\usepackage{booktabs}
\usepackage{multirow}
\usepackage{array}
\usepackage{algorithm}
\usepackage{algpseudocode}
\usepackage{xcolor}
\usepackage{url}
\usepackage[acronym]{glossaries}
\usepackage[hidelinks]{hyperref}
\usepackage{tikz}
\usetikzlibrary{arrows.meta,shapes.geometric}

\newacronym{rl}{RL}{Reinforcement Learning}
\newacronym{il}{IL}{Imitation Learning}
\newacronym{tso}{TSO}{Transmission System Operator}
\newacronym{l2rpn}{L2RPN}{Learning to Run a Power Network}
\newacronym{ots}{OTS}{Optimal Transmission Switching}
\newacronym{mcts}{MCTS}{Monte Carlo Tree Search}
\newacronym{gnn}{GNN}{Graph Neural Network}

\newcommand{\agFreq}[1]{\textit{Freq}$_{#1}$}
\newcommand{\agBaseline}{\textit{Baseline}$_{2030}$}
\newcommand{\agCover}[1]{\textit{Cover}$_{#1}$}
\newcommand{\agLineFreq}[1]{\textit{LineFreq}$_{#1}$}
\newcommand{\agLineCover}[1]{\textit{LineCover}$_{#1}$}
\newcommand{\agPairs}{+\textit{SP}}
\newcommand{\agResolve}[1]{\textit{Resolve}$_{#1}$}
\newcommand{\agSoft}[1]{\textit{Soft}$_{#1}$}

\newcommand{\agFullDC}[1]{\textit{FullDC}$_{#1}$}
\newcommand{\agCatDC}[2]{#1\,\textit{DC}$_{#2}$}

\begin{document}
\bstctlcite{IEEEexample:BSTcontrol}

\title{Remedial-Action Catalogues for Real-Time Topology Control}

\author{Mohamed~Hassouna\textsuperscript{1,2},        
        Matthijs~de~Jong\textsuperscript{3},
        Jan~Viebahn\textsuperscript{3},
        Malte~Lehna\textsuperscript{1,2},
        Clara~Holzhüter\textsuperscript{1,2},
        Bernhard~Sick\textsuperscript{2},
        and~Christoph~Scholz\textsuperscript{1,2}\\[0.6em]
{\small\itshape
\textsuperscript{1}Fraunhofer Institute for Energy Economics and Energy System Technology (IEE), Joseph-Beuys-Straße~8, 34117~Kassel, Germany\\
\textsuperscript{2}Intelligent Embedded Systems, University of Kassel, Wilhelmshöher Allee~71--73, 34121~Kassel, Germany\\
\textsuperscript{3}TenneT TSO B.V., Arnhem, The Netherlands
}%
\thanks{Corresponding author: M. Hassouna (e-mail: \url{mohamed.hassouna@iee.fraunhofer.de}).}%
\thanks{This work was supported by (i) Graph Neural Networks for Grid Control (GNN4GC), funded by the Federal Ministry for Economic Affairs and Climate Action Germany (03EI6117A), and (ii) AI4REALNET, funded by the European Union's Horizon Europe Research and Innovation program under Grant Agreement No 101119527. Views and opinions expressed are those of the authors only and do not necessarily reflect those of the European Union. Neither the European Union nor the granting authority can be held responsible for them.}}

\markboth{Preprint}{Hassouna \MakeLowercase{\textit{et al.}}: Remedial-Action Catalogues for Real-Time Topology Control}

\maketitle

\begin{abstract}
Topology control by busbar splitting is an almost cost-free remedial action against congestion. In real-time operation, every candidate action has to be verified by an AC power flow. Since the full action space is far too large for this, an agent can only consider a small catalogue of actions, usually those that a greedy expert selects most frequently. We show that the selection of the catalogue matters as much as its size. First, we select the actions jointly as a submodular cover, which rewards each action only for its marginal gain. The resulting catalogue reaches or exceeds the score of a frequency-based catalogue eight times its size with about one tenth of the computation time per decision. Second, a line-wise decomposition reduces the AC simulations per decision by more than an order of magnitude without a significantly lower score. Third, a pair search that ranks all combinations of the simulated actions with the superposition theorem and verifies only the ten best increases the mean score of every catalogue at almost no additional cost. Finally, a DC screening of the full action space scores lower than a catalogue with the same number of AC simulations. All results are obtained on two L2RPN benchmark grids based on the IEEE 118-bus system.
\end{abstract}

\begin{IEEEkeywords}
Topology control, busbar splitting, remedial actions, action space reduction, submodular optimization, superposition theorem, Learning to Run a Power Network.
\end{IEEEkeywords}

\section{Introduction}
\IEEEPARstart{T}{opology} control, the reconfiguration of substations by splitting and merging their busbars, allows \glspl{tso} to relieve congested lines at almost no operational cost. It has been studied as \gls{ots} \cite{fisher2008optimal}, and decision-support tools for congestion management screen candidate topologies before validating a shortlist with AC load flows \cite{viebahn2024gridoptions}. In real-time operation, every candidate has to be verified with an AC power flow before it is executed. An agent for this task serves as a recommender system: it proposes a topology change verified in AC, and an operator checks it against further operational aspects before it is switched \cite{bessa2026holistic,leyliabadi2025conceptual,mussi2025human}. The computation should thus take only a small part of a five-minute time step, which limits how many candidates can be verified per decision.

This limit contrasts with the size of the action space. The two benchmark grids of this work, both based on the IEEE 118-bus system, already offer $72\,957$ and $72\,973$ unitary substation actions. Driven by the \gls{l2rpn} challenges \cite{marot2021learning,serre2022reinforcement}, many agents have been developed for real-time topology control, based on search, \gls{rl}, and \gls{il} \cite{grlsurvey2024,van2025survey}. Almost all of them act on a reduced catalogue of a few hundred to two thousand actions \cite{binbinchen,lehna2023managing,dorfer2022power,lehna2024hugo,hassouna2025_soft}. The catalogue determines which remedial actions an agent can find and what a decision costs, one AC power flow per candidate.

Despite this central role, the catalogue is usually built in a preprocessing step that keeps the actions most frequently selected by a greedy expert \cite{binbinchen,lehna2023managing,dorfer2022power}. This expert simulates all actions in each critical state and selects the one with the lowest maximum line loading in the next time step. Van der Sar et al.~\cite{van2025survey} name the retention of all actions that are necessary to resolve contingencies, without making the action space too large, as an open challenge. Moreover, the frequency ranking scores every action independently: two actions that resolve the same grid states are both ranked high, while other states remain without a remedy. Alternatively, the full action space could be screened online with the linear DC approximation, validating only the best candidates in AC, as decision-support tools for operational planning do \cite{westerbeck2026mapelites,viebahn2024gridoptions}. The DC approximation, however, neglects reactive power and losses \cite{titz2025voltage}, and a topology that is favourable in DC may not be feasible in AC \cite{dehghanian2015flexible,lytaev2026genetic}. It is therefore unclear whether such a screening finds the actions of a catalogue. For actions at several substations at once, i.e., a higher topological depth, even a DC screening becomes infeasible, as the combinations grow rapidly with the number of substations.

In this work, we therefore study the catalogue itself: which actions it has to contain, how many of them have to be verified per decision, and whether a DC screening of the full action space can replace it. To attribute differences to the catalogue, we evaluate all catalogues with the same simulation-based agent on the \gls{l2rpn} environments WCCI 2022 \cite{serre2022reinforcement} and idf 2023\footnote{The idf 2023 environment is available in Grid2Op as \texttt{l2rpn\_idf\_2023}, \url{https://github.com/Grid2op/grid2op}.} of Grid2Op \cite{grid2op}. Our contributions are:
\begin{enumerate}
    \item \emph{Cover-based selection:} We construct a catalogue as a submodular cover over the states of a dataset of simulated outcomes, which selects the actions jointly instead of ranking them independently by frequency.
    \item \emph{Line-wise decomposition:} We decompose the catalogue by line and verify only that of the most loaded line.
    \item \emph{Pair search:} We rank all pairs of simulated single actions with the superposition theorem \cite{marot2026superposition} and verify only the best ones, which extends any catalogue to pairs of actions at a small additional cost.
    \item \emph{Evaluation with cost:} We evaluate all catalogues with the same agent on two grids and report the AC simulations and the computation time per decision, including a comparison with a DC screening of the full action space.
\end{enumerate}
Small cover-based catalogues outperform frequency-based ones of the same size, a line-wise catalogue matches a large global one with a fraction of its AC simulations, and a DC screening of the full action space scores below a catalogue with the same number of AC simulations. With pair search, a cover-based catalogue of $250$ actions outperforms a frequency-based catalogue of $2000$ actions on both grids with about one tenth of the computation time per decision.

\section{Related Work} \label{sec:related}

\subsection{Topology Optimization and Screening}
Topology control has been studied as an optimization problem long before the \gls{l2rpn} challenges. \gls{ots} adds binary switching variables to the optimal power flow \cite{fisher2008optimal}, and later formulations include contingency analysis \cite{hedman2009contingency} and bus splitting \cite{goldis2017shift}. They are made tractable by sensitivity factors \cite{ruiz2012tractable,goldis2017shift} or replaced by heuristic searches \cite{dehghanian2015flexible,lytaev2026genetic}. Several of these works report that topologies found with the DC power flow can be infeasible in AC \cite{dehghanian2015flexible,lytaev2026genetic}. Bus split distribution factors accelerate the DC evaluation of a busbar split with a closed formula \cite{vandijk2024bussplit}, also for simultaneous switching events \cite{vandijk2024unified} and in a voltage-sensitive linearization with reactive power and losses \cite{titz2025voltage}. A GPU solver based on low-rank updates evaluates billions of DC load flows per second and, combined with MapElites and an AC validation stage, optimizes the topology in under 15 minutes \cite{westerbeck2025accelerated,westerbeck2026mapelites}. For day-ahead congestion management at TenneT, the GridOptions tool screens all topologies in scope with DC load flows and validates 20 to 30 strategies per business day in AC \cite{viebahn2024gridoptions}. Since this takes too long for daily use, its first deployment relies on a fixed shortlist of strategies that is computed offline from historical days, i.e., on a catalogue. We test whether such a DC screening of the full action space can replace a catalogue in real-time operation, where only a few AC simulations are available per decision.

\subsection{Combinations of Topology Actions}
A single topology change is not always sufficient, and the number of combinations grows quickly. Marot et al.~\cite{marot2026superposition} extend the superposition theorem to changing grid topologies, including bus splitting and merging: the power flows after several changes are a weighted combination of the flows after the single changes, which is exact in the DC approximation. Applied to the active power of AC solutions, its error remains almost always below $1$\,MW in their experiments, whereas weights fixed to one lead to errors above $100$\,MW. The authors name the search for remedial actions as an application and recommend refining the results with AC computations close to real time, as our agent does by verifying the best pairs.

\subsection{Learning- and Search-Based Agents}
Grid2Op \cite{grid2op} has become an established benchmark for topology control with search-based, \gls{rl}, and \gls{il} agents \cite{grlsurvey2024,van2025survey}. Since a power grid is a graph, many of these agents are based on \glspl{gnn} \cite{grlsurvey2024}. De~Jong et al.~\cite{dejong2027gnn} show that a heterogeneous graph representation, which distinguishes the busbars of a substation, improves the imitation of topology actions, and that \glspl{gnn} generalize better than fully connected networks to unseen network configurations. SoftGNN \cite{hassouna2025_soft} imitates a greedy expert with soft labels over a catalogue of $2030$ actions, which we use as a baseline (Sec.~\ref{ssec:agents}). Such agents also select from a fixed set of actions, so that the catalogue limits what they can learn. Van der Sar et al.~\cite{van2025survey} find that most solutions reduce the action space to the actions that a greedy agent selects most frequently. This leaves $0.4\%$ to $2.8\%$ of the bus-splitting actions of the IEEE 118-bus grid and may exclude actions that are valuable only in combination with others. Dwivedi et al.~\cite{dwivedi2025blackout} point out that the underlying exhaustive simulation is computationally intensive. We keep this simulation as the data source and change how the catalogue is selected from it. Other works split the decision over several agents, e.g., one per power line \cite{fabrizio2025}, and thus assign the actions along the structure of the grid. In contrast, our catalogue of a line contains the actions that resolve its overloads in simulation, regardless of their substation.

\section{Problem Setting and Test Systems} \label{sec:problem}
All experiments are conducted in Grid2Op \cite{grid2op}, an established benchmark for topology control that underlies the \gls{l2rpn} challenges \cite{marot2021learning,serre2022reinforcement}. It was developed by the French \gls{tso} RTE to represent the operational constraints of real-time grid operation \cite{marot2020learning}. We use it with the solver LightSim2Grid \cite{lightsim2grid} and adopt its terminology of observations, actions, and agents, although our agents are not trained.

\subsection{Topology Control in Grid2Op} \label{ssec:grid2op}
The environment proceeds in time steps of five minutes, and a scenario covers one week ($2\,017$ time steps of generation and load profiles, including planned maintenance). In every time step, the agent observes the loading $\rho_l$ of each line $l$ relative to its thermal limit, with the maximum $\rho_{max} = \max_l \rho_l$, and can execute an action. Each substation has two busbars, and every element of the substation (a generator, a load, a storage unit, or the end of a line) is connected to one of them. Reassigning the elements changes the paths of the power flows and can thus relieve an overloaded line. As in \cite{lehna2024hugo,hassouna2025_soft}, we restrict the agents to these reconfigurations, which come at no operational cost. A substation with $n$ elements can assign them to its two busbars in up to $2^{n-1}$ ways, counting the swap of the busbars once, of which Grid2Op keeps those in which each busbar is connected to at least one line. The set $\mathcal{A}$ of unitary topology actions, i.e., actions that reconfigure exactly one substation, is the sum of these assignments over all substations. It grows exponentially with the number of elements per substation, but only linearly with the number of substations, and contains $72\,957$ and $72\,973$ actions on the two grids.

Four rules of Grid2Op shape the problem. An agent may only reconfigure one substation per time step (in idf 2023, one per area), and a reconfigured substation or a switched line cannot be modified again for three time steps, which models the recovery time of the switching equipment \cite{marot2020learning}. A line is disconnected by the overflow protection if its loading exceeds $100\%$ for more than three consecutive time steps or $200\%$ at once, which models the delay of the protection relays, and it can only be reconnected one hour later. Finally, an opponent disconnects lines from a predefined set at random points in time, which models unplanned outages. The agents therefore also have to resolve the overloads that follow an outage, i.e., act correctively in N-1 situations.

An episode ends early when the power flow no longer converges or a load or a generator is disconnected, mostly after a cascade of line disconnections. Grid2Op uses this early end as a simplified model of a blackout, which in real grids also results from cascading disconnections of overloaded lines \cite{marot2021learning}. The load of the remaining time steps counts as not supplied (Sec.~\ref{ssec:metrics}). The main goal of an agent is therefore to keep the grid in operation until the end of the scenario.

Grid2Op provides the method \verb|obs.simulate()|, which computes the AC power flow of the next time step for an action based on a forecast of generation and load. Our agents use it to verify candidates from a catalogue $\mathcal{C} \subseteq \mathcal{A}$ of $N = |\mathcal{C}|$ actions, selected offline, and execute the candidate with the lowest simulated maximum line loading (Sec.~\ref{ssec:agent}).

\subsection{Test Systems} \label{ssec:testsystems}
We use the environments of the \gls{l2rpn} challenges WCCI 2022 \cite{serre2022reinforcement} and idf 2023. Both are based on the IEEE 118-bus system with $186$ lines (including $13$ transformers) and $62$ generators, of which $42$ are renewable. WCCI 2022 represents an electricity mix for the year 2050 \cite{serre2022reinforcement}, and its opponent attacks one of $23$ lines on average once a day for about four hours. The scenarios of idf 2023 cover the year 2035 and have thermal limits that are $28\%$ higher in sum. The idf 2023 environment divides the grid into three areas with one opponent each, which attacks one of $6$, $10$, or $6$ lines on average every $32$\,h for about two hours. It provides forecasts of up to one hour, but our agents only use the next step.

\section{Method} \label{sec:method}
\begin{figure*}[t]
    \centering
    \begin{tikzpicture}[
    font=\footnotesize,
    >={Stealth[length=4pt]},
    box/.style={draw, thin, align=center, inner sep=3pt, minimum height=0.6cm},
    decision/.style={draw, thin, diamond, aspect=2.6, inner sep=1.5pt, align=center},
    flow/.style={->, thin},
    cell/.style={draw=black!35, line width=0.3pt, fill=white},
    best/.style={draw=black!35, line width=0.3pt, fill=black!80},
    res/.style={draw=black!35, line width=0.3pt, fill=black!25},
]
\def\csz{0.44} 
\def\gx{4.1}   
\def\gy{4.1}   

\node[anchor=west] at (0, 4.8) {\textbf{(a) Offline: catalogue construction}};

\node[box, text width=2.6cm] (sim) at (1.5, 3.0)
    {Greedy expert on the training scenarios: simulate every action $a \in \mathcal{A}$ in every state $s$\\[1pt] $\Rightarrow \rho_{max}(s,a)$};
\draw[flow] (sim.east) -- (3.5, 3.0);

\node[anchor=east] at (9.85, 4.8) {Select $N = 2$ actions};

\foreach \i in {1,...,5}
    \foreach \j in {1,...,8}
        \path[cell] ({\gx+(\j-1)*\csz}, {\gy-\i*\csz}) rectangle ++(\csz, \csz);
\foreach \i/\j in {1/1, 1/2, 1/3, 2/4, 2/5, 3/6, 4/7, 5/8}
    \path[best] ({\gx+(\j-1)*\csz}, {\gy-\i*\csz}) rectangle ++(\csz, \csz);
\foreach \i/\j in {1/4, 1/5, 2/2, 2/3, 4/6, 4/8}
    \path[res] ({\gx+(\j-1)*\csz}, {\gy-\i*\csz}) rectangle ++(\csz, \csz);
\foreach \j in {1,...,8}
    \node at ({\gx+(\j-0.5)*\csz}, {\gy+0.2}) {$s_{\j}$};
\foreach \i in {1,...,5}
    \node[anchor=east] at ({\gx-0.03}, {\gy-(\i-0.5)*\csz}) {$a_{\i}$};

\node at (8.0, {\gy+0.2}) {$n(a)$};
\node at (8.65, {\gy+0.2}) {Freq.};
\node at (9.35, {\gy+0.2}) {Cover};
\foreach \i/\n in {1/3, 2/2, 3/1, 4/1, 5/1}
    \node at (8.0, {\gy-(\i-0.5)*\csz}) {$\n$};
\foreach \i in {1, 2}
    \node at (8.65, {\gy-(\i-0.5)*\csz}) {$\checkmark$};
\foreach \i in {1, 4}
    \node at (9.35, {\gy-(\i-0.5)*\csz}) {$\checkmark$};

\node[anchor=east] at ({\gx+8*\csz}, 1.5) {states resolved:};
\node at (8.65, 1.5) {$5/8$};
\node at (9.35, 1.5) {$8/8$};

\path[best] (3.1, 0.89) rectangle ++(0.22, 0.22);
\node[anchor=west] at (3.35, 1.0) {best action};
\path[res] (5.05, 0.89) rectangle ++(0.22, 0.22);
\node[anchor=west] at (5.3, 1.0) {resolves};
\path[cell] (6.6, 0.89) rectangle ++(0.22, 0.22);
\node[anchor=west] at (6.85, 1.0) {does not resolve};

\draw[dashed, black!45] (10.0, 0.75) -- (10.0, 3.65) (10.0, 4.15) -- (10.0, 5.0);   

\node[anchor=west] at (10.2, 4.8) {\textbf{(b) Online: agent} (activated if $\rho_{max} \geq 95\%$)};

\node[box, text width=3.6cm] (verify) at (13.9, 3.9)
    {Simulate \textit{DoNothing} and every action of $\mathcal{C}$ in AC};
\node[decision] (dec) at (13.9, 2.5) {best $\rho_{max} < 100\%$?};
\node[box, text width=1.75cm] (exec) at (17.15, 2.5) {Execute the best action or pair};
\node[box, text width=5.0cm] (pairs) at (13.9, 1.15)
    {Pair search: rank all pairs by superposition, verify the $10$ best in AC};

\draw[flow] (verify) -- (dec);
\draw[flow] (dec) -- node[above] {yes} (exec);
\draw[flow] (dec) -- node[left] {no} (pairs);
\draw[flow] (pairs.east) -| (exec.south);

\draw[flow] (9.85, 3.9) -- (verify.west);
\node[anchor=south] at (10.9, 3.93) {catalogue $\mathcal{C}$};
\end{tikzpicture}
    \caption{Overview. (a) Offline, all actions are simulated in the states of a greedy expert. The frequency ranking selects $a_1$ and $a_2$, which resolve the same states, the cover $a_1$ and $a_4$, which resolve all. (b) Online, the agent verifies the catalogue in AC and, if no action resolves the overload, the ten best pairs.}
    \label{fig:overview}
\end{figure*}
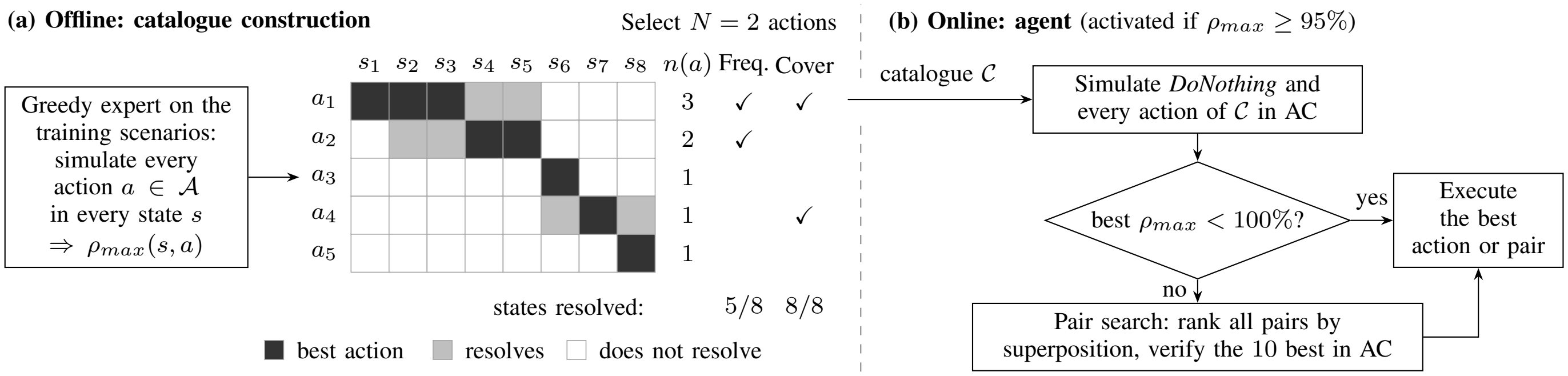

Fig.~\ref{fig:overview} gives an overview of our approach. We first describe the agent that is shared by all experiments and the dataset from which all catalogues are derived, then the catalogues, the pair search, and the DC screening of the full action space.

\subsection{Simulation-Based Agent and Cost} \label{ssec:agent}
Let $\mathcal{C} \subseteq \mathcal{A}$ denote a catalogue. Following \cite{lehna2023managing,lehna2024hugo}, the agent is only activated if the maximum line loading $\rho_{max}$ of the current observation reaches $95\%$. In that case, it first simulates the \textit{DoNothing} action and then every action $a \in \mathcal{C}$. For a grid state $s$ and an action $a$, let $\rho_l(s,a)$ denote the simulated loading of line $l$ in the next time step and $\rho_{max}(s,a) = \max_l \rho_l(s,a)$ its maximum. $\rho^{dn}_l(s)$ and $\rho^{dn}_{max}(s)$ denote the corresponding loadings of the \textit{DoNothing} action. In the description of the agent, $s$ is the current state and we omit it. The agent selects the action with the lowest $\rho_{max}(a)$ and executes it only if it improves on the forecast without intervention ($\rho_{max}(a) < \rho^{dn}_{max}$). Otherwise, the agent does nothing. We compare against the simulated \textit{DoNothing} action instead of the current loading, since both simulations use the same forecast of generation and load. This isolates the effect of the action, as in the catalogue construction (Sec.~\ref{ssec:freq}).

The overflow protection also applies within a simulation. An action can therefore appear to lower the maximum loading only because a heavily loaded line is disconnected in the simulated time step. The agent discards every action whose simulation leaves a line out of service that is in service both in the current state and in the \textit{DoNothing} forecast.

In every time step, the agent adds the reconnection of a disconnected line to its action if this is allowed, choosing the line with the lowest simulated maximum loading. In a stable grid ($\rho_{max} < 95\%$), it also returns the grid towards its base topology, in which all elements of a substation are connected to the same busbar, as in \cite{lehna2023managing,lehna2024hugo} and \cite{hassouna2025_soft}. If all lines are in service, it simulates the reversion of each split substation and executes one whose simulated maximum loading stays below both the current one and $80\%$, which prevents the topology from drifting away from the base operating state.

The cost of this agent is dominated by the AC simulations. We therefore measure the cost of a catalogue by the number of simulations per decision (activated time step), which amounts to $N+1$ for the exhaustive search of $N$ actions. If disconnected lines can be reconnected, the agent simulates each candidate together with each of these reconnections, so that a decision can require more simulations than there are candidates.

\subsection{Dataset of Simulated Outcomes} \label{ssec:data}
All catalogues of a grid are derived from one dataset, which we collect similar to \cite{hassouna2025_soft}: a greedy expert runs through the training scenarios. Whenever $\rho_{max}$ exceeds $95\%$, it simulates the \textit{DoNothing} action and all actions $a \in \mathcal{A}$, stores their line loadings, and executes the best one if it improves on the \textit{DoNothing} action. This results in a set of grid states $\mathcal{D}$ and, for each state $s \in \mathcal{D}$ and action $a \in \mathcal{A}$, the simulated maximum line loading $\rho_{max}(s,a)$. Consistent with the rejection rule of the agent, we set it to $\infty$ if the power flow does not converge or the simulation disconnects a line that carries current in the \textit{DoNothing} forecast. The dataset comprises $58\,761$ states from $1624$ training scenarios of WCCI 2022 and $31\,209$ states from $728$ training scenarios of idf 2023 (Sec.~\ref{sec:setup}). WCCI 2022 yields almost twice as many states, since it provides more than twice as many training scenarios.

\subsection{Frequency-Based Catalogues} \label{ssec:freq}
The established approach to reduce the action space relies on the decisions of a greedy expert \cite{binbinchen,lehna2023managing,dorfer2022power}. It counts how often each action is selected by the expert and keeps the most frequent actions. We reproduce this approach on our dataset as a baseline. For each state $s \in \mathcal{D}$, we determine the best action $a^*(s) = \arg\min_{a \in \mathcal{A}} \rho_{max}(s,a)$ and count it if it improves on the \textit{DoNothing} action and brings the maximum line loading below $100\%$, i.e.,
\begin{equation} \label{eq:freq}
    n(a) = \left| \{ s : a^*(s) = a,\, \rho_{max}(s,a) < \bar{\tau}_s \} \right| ,
\end{equation}
with $\bar{\tau}_s = \min(\rho^{dn}_{max}(s), 1)$.
The frequency-based catalogue \agFreq{N} consists of the $N$ actions with the highest count $n(a)$. On our datasets, $8226$ and $5530$ actions are counted at least once on WCCI 2022 and idf 2023, respectively.

\subsection{Cover-Based Catalogues} \label{ssec:cover}
The frequency ranking of Eq.~\eqref{eq:freq} scores every action independently. Two actions that resolve similar grid states are both ranked high, although the second one adds little to the first, while less frequent grid states remain without a remedy.

We therefore select the actions jointly, as a set in which an action is only rewarded for its marginal gain over the actions already selected. We say that an action $a$ \textit{resolves} a state $s$ if it brings the maximum line loading below both the \textit{DoNothing} forecast and $95\%$, i.e., if $\rho_{max}(s,a) < \tau_s$ with $\tau_s = \min(\rho^{dn}_{max}(s), 0.95)$. The threshold of $95\%$ equals the activation threshold of the agent (Sec.~\ref{ssec:agent}). For a set of actions $\mathcal{P} \subseteq \mathcal{A}$, we count the number of actions that resolve the state $s$ as
\begin{equation} \label{eq:resolve}
    c_s(\mathcal{P}) = \left| \{ a \in \mathcal{P} : \rho_{max}(s,a) < \tau_s \} \right| .
\end{equation}
In addition, we measure how close the best action of $\mathcal{P}$ comes to the best action of the full action space. With the improvement $u(s,a) = \max(\rho^{dn}_{max}(s) - \rho_{max}(s,a), 0)$ of an action over the \textit{DoNothing} action, the quality of $\mathcal{P}$ in the state $s$ is given by
\begin{equation}
    q_s(\mathcal{P}) = \frac{\max_{a \in \mathcal{P}} u(s,a)}{\max_{a \in \mathcal{A}} u(s,a)} \in [0,1] ,
\end{equation}
where we set $q_s(\mathcal{P}) = 0$ if $\mathcal{P} = \emptyset$ or if no action improves the state at all. For a cover-based catalogue of at most $N$ actions, we solve
\begin{equation} \label{eq:cover}
    \max_{\mathcal{P} \subseteq \mathcal{A},\, |\mathcal{P}| \leq N} \; \sum_{s \in \mathcal{D}} \Bigg( q_s(\mathcal{P}) + \sum_{k=1}^{\min(c_s(\mathcal{P}),\, 5)} \lambda[k] \Bigg),
\end{equation}
with $\lambda = (1, 0.5, 0.3, 0.2, 0.1)$. The second term rewards a state once with $\lambda[1] = 1$ as soon as one action of $\mathcal{P}$ resolves it. Further resolving actions serve as alternatives, e.g., if the first action is not available due to a cooldown, and are rewarded with decreasing values up to the fifth action. The first term additionally accounts for the states that no single action resolves, where at least the loading should be reduced as much as possible. We did not optimize the values of $\lambda$. Sec.~\ref{ssec:res_cover} shows that the advantage over the frequency-based catalogues remains without the alternatives, i.e., with $\lambda = (1)$.

Solving this problem exactly is intractable, since already the maximum coverage problem, which corresponds to the second term with $\lambda = (1)$, is NP-hard. Both terms of Eq.~\eqref{eq:cover}, however, are monotone and submodular: the marginal gain of an action can only decrease when actions are added to $\mathcal{P}$. The greedy selection, which adds the action with the largest marginal gain, reaches at least $1-1/e \approx 63\%$ of the optimum \cite{nemhauser1978analysis}.

The greedy selection also yields an ordered catalogue: its first $N$ actions form \agCover{N}, and one run provides the catalogues of all sizes. On our datasets, the selection ends after $8514$ and $5719$ actions on WCCI 2022 and idf 2023, respectively, as no remaining action increases the objective.

To separate the joint selection from crediting several actions per state, we also rank the actions independently: \agResolve{N} consists of the $N$ actions that resolve the most states, i.e., with the largest $|\{ s \in \mathcal{D} : \rho_{max}(s,a) < \tau_s \}|$, and \agSoft{N} of the $N$ actions with the largest improvement normalized per state, $\sum_{s \in \mathcal{D}} u(s,a) / \sum_{a' \in \mathcal{A}} u(s,a')$, where only actions that bring the maximum line loading below $100\%$ are counted.

\subsection{Line-Wise Decomposition} \label{ssec:linewise}
Different lines are relieved by different actions. An agent with a global catalogue, however, simulates all of its actions regardless of which line is overloaded. We therefore decompose the catalogue by line. For each state $s \in \mathcal{D}$, let $l^*(s) = \arg\max_l \rho^{dn}_l(s)$ be the line with the highest loading in the \textit{DoNothing} forecast. We split the dataset into the subsets $\mathcal{D}_l = \{ s \in \mathcal{D} : l^*(s) = l \}$ and run the cover selection separately on each $\mathcal{D}_l$, which results in one ordered catalogue per line. The line catalogue $\mathcal{C}_l$ then consists of the first $K$ actions selected for line $l$, complemented by the first $B$ actions of the global cover-based catalogue not yet in it, which serve as a fallback for lines with few states. For such lines, the selection may end before $K$ actions, so that their catalogue is shorter. We denote this layout as \agLineCover{K+B}, and as \agLineCover{K} for $B = 0$. In total, $162$ and $132$ lines have a catalogue of their own on WCCI 2022 and idf 2023.

For comparison, the line-wise frequency-based catalogues \agLineFreq{K+B} have the same layout, with the counts of Eq.~\eqref{eq:freq} per line over $\mathcal{D}_l$ and the global ranking as fallback.

The agent of Sec.~\ref{ssec:agent} searches the catalogue $\mathcal{C}_{l^*}$ of the line with the highest forecasted loading instead of a global catalogue, which requires no additional simulation, since the \textit{DoNothing} action is simulated anyway. For a line without states in the dataset, $\mathcal{C}_l$ consists of the $B$ shared actions only, and for $B = 0$ the agent does nothing.

\subsection{Pair Search with the Superposition Theorem} \label{ssec:pairs}
In some grid states, no single action resolves the congestion, e.g., when two regions of the grid are overloaded at the same time. The pair search is triggered if neither the \textit{DoNothing} action nor the best single action brings the maximum line loading below $100\%$. Since the number of pairs grows quadratically with the size of the catalogue, the agent estimates all pairs from the simulations it has already performed with the superposition theorem for flexible grids \cite{marot2026superposition} and verifies only the most promising ones. We use the theorem and its weights unchanged and contribute their use within the search.

\paragraph{Candidates} The set $\Sigma$ of valid simulated single actions contains a global catalogue or, for line-wise catalogues, the catalogues of the at most three lines overloaded in the \textit{DoNothing} forecast, which the agent simulates in addition.

\paragraph{Superposition estimate} If the change in line loadings caused by action $a$ does not depend on whether action $b$ is applied, and vice versa, e.g., for electrically distant substations, the changes add up:
\begin{equation} \label{eq:plainsum}
    \hat{\rho}_l(a,b) = \rho_l(a) + \rho_l(b) - \rho^{dn}_l ,
\end{equation}
with the maximum $\hat{\rho}_{max}(a,b) = \max_l \hat{\rho}_l(a,b)$. This corresponds to the theorem with unit weights, applied to the loadings instead of the flows, and is inexact whenever an action reverses the direction of a flow. The power flows $f$ after a combination of topology changes are a weighted combination of the flows after the single changes and in the reference state. This combination is exact in the DC approximation \cite{marot2026superposition}:
\begin{equation} \label{eq:theorem}
    f(a,b) = \beta_a f(a) + \beta_b f(b) + (1 - \beta_a - \beta_b) f^{dn} .
\end{equation}
Let $x_a$ denote the active power that flows between the two groups of elements that $a$ separates (for a merge of two busbars, the difference of their voltage angles), and $\gamma_{ab}$ the ratio of $x_a$ after the action $b$ and in the reference state. Then
\begin{equation} \label{eq:weights}
    \beta_a = \frac{\gamma_{ab}}{d} , \quad \beta_b = \frac{\gamma_{ba}}{d} , \quad d = 1 - (1-\gamma_{ab})(1-\gamma_{ba}) .
\end{equation}
For $\gamma_{ab} = \gamma_{ba} = 1$, Eq.~\eqref{eq:theorem} reduces to Eq.~\eqref{eq:plainsum}, and both estimates only require the simulations of the single actions. We apply Eq.~\eqref{eq:theorem} to the active power only. As a heuristic, we take the reactive power and the voltage from the plain sum. We also fall back to the plain sum where the weights are not available, e.g., for a substation that is already split, or where the weighted estimate deviates from it by more than $100\%$ of the thermal limit on a line. This happens when $d$ in Eq.~\eqref{eq:weights} is close to zero. We refer to Eq.~\eqref{eq:plainsum} as the plain sum and to Eqs.~\eqref{eq:theorem}--\eqref{eq:weights} as the weighted estimate.

\paragraph{Verification} The $n = 10$ pairs at different substations with the lowest $\hat{\rho}_{max}$ are verified by simulation. The number $n$ bounds the cost of the search. On WCCI 2022, where only one substation may be reconfigured per time step, the agent simulates the second action on the state after the first one with the same forecast and uses this final state for both orders of the pair. On idf 2023, a pair in different areas may be executed at once (Sec.~\ref{ssec:grid2op}), so that it is simulated as one combined action and treated like a single action, whereas pairs within one area are verified as on WCCI 2022.

\paragraph{Selection} Since a line is disconnected after more than three time steps above $100\%$, the agent does not only compare the loading, but also how long the grid can sustain it. Each option $c$ is evaluated over the next two time steps with the key
\begin{equation} \label{eq:key}
    \kappa(c) = \big( n_{trip}(c),\; -m(c),\; \rho^{(2)}_{max}(c),\; \rho^{(1)}_{max}(c) \big) ,
\end{equation}
where $n_{trip}$ denotes the number of lines that are disconnected due to their overload, $m$ the number of time steps before the next line would be disconnected, and $\rho^{(2)}_{max}$ and $\rho^{(1)}_{max}$ the maximum line loading after the second and the first time step. The options are the \textit{DoNothing} action, all actions in $\Sigma$, and the verified pairs in both orders. For the \textit{DoNothing} action and the single actions, the state after the first time step is assumed to persist, and for a pair, the first time step is given by the simulation of its first action. The agent compares the options lexicographically and selects the one with the lowest key. It thus first prefers options that disconnect fewer lines, among them the one that leaves more time before a line is disconnected, and only then the lower loading after two and after one time step. For example, an option that relieves a line that has already been overloaded for three time steps but newly loads another line to $105\%$ is preferred over an option that keeps the first line at $102\%$, since the latter disconnects it in the next time step. When the search is triggered, the agent thus also selects among the single actions by the key instead of the lowest loading. Otherwise, it acts as in Sec.~\ref{ssec:agent}.

\paragraph{Execution} If a pair over two time steps is selected, the agent executes its first action and stores the second one. In the next time step, the stored action is simulated again and only executed if its key is lower than the one of the \textit{DoNothing} action. The rejection rule of Sec.~\ref{ssec:agent} applies to every option. The pair search thus adds at most the simulations of the additional line catalogues and two per verified pair. The suffix \agPairs{} denotes pair search with the weighted estimate.

\subsection{DC Screening of the Full Action Space} \label{ssec:dc}
An alternative to a catalogue is to screen the full action space online with the linear DC approximation and to verify only the best candidates in AC. We correct the DC power flow with the AC solution of the \textit{DoNothing} forecast, which the agent simulates anyway: for each candidate $a$, the active power flow of each line is estimated as $\hat{P}_l(a) = P^{ac}_l(dn) + P^{dc}_l(a) - P^{dc}_l(dn)$, while the reactive power and the voltage are taken from the AC \textit{DoNothing} forecast. We solve one DC power flow per candidate with the DC solver of LightSim2Grid \cite{lightsim2grid}, without the low-rank updates of \cite{vandijk2024bussplit,vandijk2024unified,westerbeck2025accelerated}, and discard candidates at substations in cooldown or whose DC power flow fails. The $k$ candidates with the lowest estimated maximum loading are verified in AC, and the agent proceeds as in Sec.~\ref{ssec:agent}. We denote this agent as \agFullDC{k}, and the same screening within a catalogue as \agCatDC{\agCover{N}}{k}.

\section{Experimental Setup} \label{sec:setup}
\subsection{Data and Test Scenarios} \label{ssec:scenarios}
On WCCI 2022, we collect the dataset of Sec.~\ref{ssec:data} on the public training scenarios and evaluate on the $52$ scenarios of the test environment provided by RTE \cite{serre2022reinforcement}, as in \cite{lehna2024hugo,hassouna2025_soft}. Since idf 2023 has no separate test environment, we split its $832$ scenarios ourselves: for each of the $52$ weeks of the year, we draw two of its $16$ scenarios at random, one for validation and one for testing, and collect the data on the remaining $728$. As in the test environment of WCCI 2022, test and training scenarios share the calendar weeks but differ in their generation and load. On both grids, no test scenario was used for the data collection or any catalogue. As in \cite{lehna2024hugo,hassouna2025_soft}, all agents use the same $20$ seeds ($1040$ episodes per grid).

\subsection{Agents} \label{ssec:agents}
All agents share the agent of Sec.~\ref{ssec:agent} and differ only in their catalogue and in whether the pair search is enabled. We evaluate frequency- and cover-based catalogues of $60$ to $2000$ actions, their line-wise counterparts, the pair search on global and line-wise catalogues, and the DC screening on the full action space and within catalogues (Fig.~\ref{fig:sizesweep} and Table~\ref{tab:agents}). On WCCI 2022, we include the catalogue of \cite{lehna2024hugo,hassouna2025_soft} as \agBaseline{}. It was constructed independently of our data and consists of the $2000$ most frequent actions of the winner of the \gls{l2rpn} 2022 challenge \cite{dorfer2022power} and $30$ expert actions selected by RTE, which are specific to this grid. The catalogue size, the line-wise layout, and the number of screened actions are reported as sweeps without selecting a configuration. All other settings are fixed as described in Sec.~\ref{sec:method}. The code and the catalogues will be made publicly available upon acceptance.

\begin{figure*}[t]
    \centering
    \includegraphics[width=\textwidth]{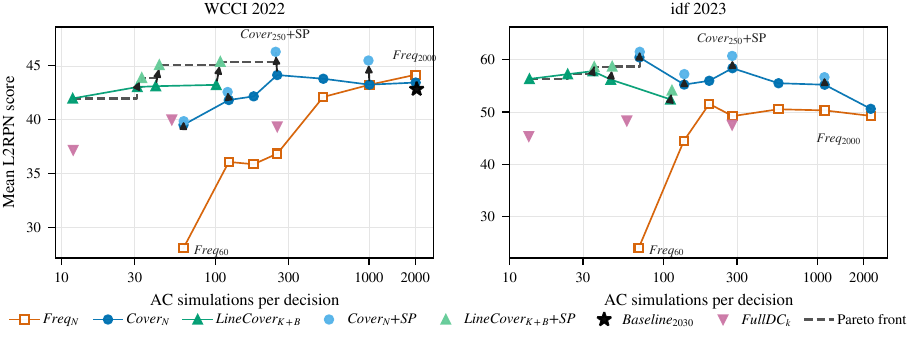}
    \caption{Mean score against the AC simulations per decision (log scale). Arrows connect a catalogue to the same catalogue with pair search. Dashed: Pareto front of the agents shown, by mean score.}
    \label{fig:frontier}
\end{figure*}

\subsection{Metrics} \label{ssec:metrics}
We report the \gls{l2rpn} score of the 2022 challenge \cite{serre2022reinforcement} on both grids, since the score of the idf 2023 challenge additionally rewards alerts to the operator and the use of renewable energy ($25\%$ and $15\%$ of the score \cite{grid2op}), which our topology-only agents do not address. The score is based on the operational cost of an episode, in which the load that is not supplied after an early end is charged at the highest marginal cost. It maps this cost piecewise linearly to a value between $-100$ and $100$: the \textit{DoNothing} agent receives $0$, and an agent that achieves its cost without overflow disconnections receives $80$. In addition, we report the share of completed episodes.

We report the simulations per decision (Sec.~\ref{ssec:agent}) as the average over all activations and episodes, including all simulations of the pair search. Furthermore, we report the overall wall-clock time per decision. The number of simulations does not depend on the hardware or the implementation, whereas the time depends on both and also includes the computations outside the simulations, e.g., the DC screening or the estimation of pairs. Each scenario is evaluated in a single process on one CPU thread. The $52$ scenarios of a seed run in parallel on one compute node with an AMD EPYC 7742 or 7662 processor, with two processes per physical core.

Since all agents face identical seeds and scenarios, we compare two agents by their paired score differences per episode. As episodes that share a seed or a scenario are not independent, we compute the standard error of the mean difference with two-way clustering over seeds and scenarios \cite{cameron2011robust}. We report differences as mean $\pm$ standard error and consider a difference significant if its two-sided p-value from the normal approximation is below $0.05$. To account for multiple comparisons, we group the confirmatory comparisons of each grid by research question and adjust their p-values with the Holm procedure \cite{holm1979simple} within each group. The groups are the cover-based against the frequency-based catalogue at each of the seven sizes, \agCover{250}\agPairs{} against \agFreq{2000} and \agBaseline{}, the line-wise cover-based against the line-wise frequency-based catalogues, each catalogue with against without pair search, and the weighted estimate against the plain sum. On idf 2023, the ablation of the cover objective, together with the independent rankings (Sec.~\ref{ssec:res_cover}), forms a further group. All other p-values are not adjusted. For a difference that is not significant, the $95\%$ confidence interval (mean $\pm 1.96$ standard errors) bounds the possible loss.

\section{Results} \label{sec:results}
We summarize all agents in Table~\ref{tab:agents} and visualize the score of the main agents against the AC simulations per decision in Fig.~\ref{fig:frontier}. In the text, we report values as WCCI 2022 / idf 2023 and only name a grid where the results differ.

\begin{table*}[t]
    \centering
    \caption{Agents on both grids ($20$ seeds, $52$ test scenarios). \textit{Sim.}: AC simulations and \textit{Time}: wall-clock time per decision; \textit{Score}: mean \gls{l2rpn} score (standard deviation of the $20$ seed means); \textit{Compl.}: completed episodes. Highest score per grid in bold; --: not evaluated; n/a: not applicable.}
    \label{tab:agents}
    \footnotesize
    \setlength{\tabcolsep}{4.5pt}
    \begin{tabular}{@{}l rrrr@{\hspace{2.5em}}rrrr@{}}
        \toprule
        & \multicolumn{4}{c}{WCCI 2022} & \multicolumn{4}{c}{idf 2023} \\
        \cmidrule(lr){2-5} \cmidrule(l){6-9}
        Agent & Sim. & Time [s] & Score & Compl. [\%] & Sim. & Time [s] & Score & Compl. [\%] \\
        \midrule
        \multicolumn{9}{@{}l}{\textbf{Frequency-based}} \\
\agFreq{60} & 62 & 1.99 & 28.11 (3.76) & 21.8 & 69 & 2.57 & 24.03 (4.13) & 25.6 \\
\agFreq{250} & 253 & 8.52 & 36.86 (2.71) & 25.6 & 281 & 11.02 & 49.24 (4.10) & 56.8 \\
\agFreq{1000} & 1008 & 37.58 & 43.24 (2.94) & 34.4 & 1114 & 51.06 & 50.33 (4.43) & 58.1 \\
\agFreq{2000} & 2013 & 82.90 & 44.18 (3.27) & 33.7 & 2218 & 111.92 & 49.28 (3.17) & 57.6 \\
\agBaseline & 2044 & 85.83 & 42.85 (3.47) & 33.8 & \multicolumn{4}{c}{\textit{n/a}} \\
\addlinespace[2pt]
\midrule
\multicolumn{9}{@{}l}{\textbf{Cover-based}} \\
\agCover{60} & 62 & 2.24 & 39.53 (3.69) & 32.0 & 70 & 2.86 & 60.45 (3.48) & 68.4 \\
\agCover{120} & 123 & 4.13 & 41.83 (4.02) & 33.6 & 136 & 5.85 & 55.26 (4.60) & 62.7 \\
\agCover{250} & 253 & 9.02 & 44.15 (3.59) & 34.7 & 281 & 11.81 & 58.39 (3.58) & 65.9 \\
\agCover{1000} & 1008 & 38.46 & 43.26 (2.82) & 34.3 & 1114 & 50.07 & 55.23 (4.43) & 63.3 \\
\agCover{2000} & 2014 & 82.11 & 43.45 (3.53) & 33.5 & 2219 & 108.78 & 50.62 (4.44) & 58.4 \\
\addlinespace[2pt]
\midrule
\multicolumn{9}{@{}l}{\textbf{Line-wise}} \\
\agLineFreq{30+10} & 40 & 1.28 & 39.72 (2.85) & 30.3 & 44 & 1.65 & 47.03 (4.98) & 51.1 \\
\agLineFreq{100} & 99 & 3.43 & 42.96 (2.93) & 33.1 & 105 & 4.45 & 52.14 (3.62) & 56.4 \\
\agLineCover{10} & 12 & 0.36 & 41.98 (4.08) & 34.5 & 13 & 0.48 & 56.34 (3.77) & 63.3 \\
\agLineCover{10+10} & \multicolumn{4}{c}{\textit{--}} & 24 & 1.01 & 57.25 (4.16) & 63.4 \\
\agLineCover{20+10} & 31 & 1.02 & 43.04 (3.37) & 34.4 & 35 & 1.53 & 57.82 (4.53) & 64.4 \\
\agLineCover{30+10} & 41 & 1.38 & 43.11 (2.92) & 33.8 & 45 & 1.92 & 56.21 (3.42) & 63.5 \\
\agLineCover{100} & 102 & 3.70 & 43.24 (3.17) & 34.4 & 111 & 4.75 & 52.44 (3.61) & 58.7 \\
\addlinespace[2pt]
\midrule
\multicolumn{9}{@{}l}{\textbf{With pair search}} \\
\agCover{60}\agPairs & 62 & 2.32 & 39.87 (4.29) & 32.1 & 70 & 2.84 & \textbf{61.52} (3.40) & 69.9 \\
\agCover{120}\agPairs & 121 & 4.14 & 42.58 (3.52) & 34.3 & 137 & 5.75 & 57.26 (4.09) & 64.4 \\
\agCover{250}\agPairs & 247 & 8.32 & \textbf{46.30} (3.81) & 37.3 & 279 & 12.91 & 60.73 (3.11) & 69.0 \\
\agCover{1000}\agPairs & 993 & 38.32 & 45.49 (2.94) & 36.3 & 1110 & 51.08 & 56.67 (4.15) & 64.7 \\
\agLineCover{20+10}\agPairs & 33 & 1.11 & 43.89 (3.59) & 36.2 & 36 & 1.45 & 58.65 (3.91) & 66.1 \\
\agLineCover{30+10}\agPairs & 43 & 1.44 & 45.09 (2.87) & 36.0 & 46 & 1.85 & 58.72 (2.86) & 66.8 \\
\agLineCover{100}\agPairs & 108 & 3.81 & 45.38 (2.53) & 35.6 & 113 & 4.86 & 54.13 (3.26) & 61.0 \\
\addlinespace[2pt]
\midrule
\multicolumn{9}{@{}l}{\textbf{DC screening}} \\
\agFullDC{10} & 12 & 11.93 & 37.20 (2.44) & 27.7 & 13 & 13.96 & 45.39 (4.15) & 49.6 \\
\agFullDC{50} & 52 & 13.41 & 40.01 (3.46) & 31.8 & 58 & 15.86 & 48.36 (4.50) & 51.5 \\
\agFullDC{250} & 253 & 24.36 & 39.37 (3.50) & 30.4 & 279 & 27.31 & 47.55 (5.67) & 52.3 \\
\agCatDC{\agCover{250}}{10} & 12 & 0.38 & 43.68 (3.35) & 33.2 & 13 & 0.53 & 54.84 (4.37) & 61.2 \\
\agCatDC{\agCover{1000}}{10} & 12 & 0.52 & 41.91 (2.70) & 34.7 & 13 & 0.67 & 52.17 (5.06) & 58.7 \\
\agCatDC{\agLineCover{100}}{10} & 12 & 0.38 & 44.05 (3.36) & 33.8 & 13 & 0.51 & 53.24 (5.43) & 58.8 \\
\agCatDC{\agLineCover{100}}{5} & 7 & 0.21 & 42.27 (3.42) & 32.8 & 8 & 0.28 & 53.78 (5.32) & 59.7 \\
 
        \bottomrule
    \end{tabular}
\end{table*}

\subsection{Cover-Based vs.\ Frequency-Based Catalogues} \label{ssec:res_cover}
\begin{figure}[t]
    \centering
    \includegraphics[width=\columnwidth]{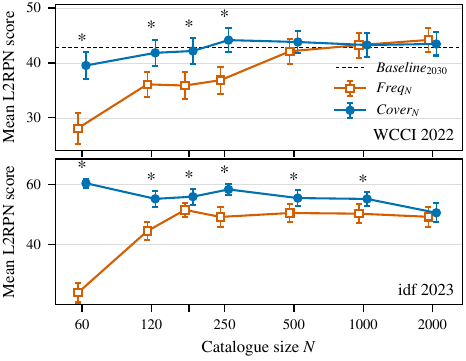}
    \caption{Mean score against the catalogue size $N$ (log scale). Error bars: two-way clustered standard error of each mean. $*$: significant difference after the Holm adjustment over the seven sizes, based on the paired differences. Overlapping error bars therefore do not imply a non-significant difference.}
    \label{fig:sizesweep}
\end{figure}

For small catalogues, the frequency ranking collapses (Fig.~\ref{fig:sizesweep}): with $60$ actions, \agCover{60} scores $11.43 \pm 2.07$ / $36.43 \pm 2.61$ points higher than \agFreq{60} at the same number of simulations. The cover-based catalogue is significantly better up to $250$ actions on both grids (Holm-adjusted $p \leq 0.002$ / $p \leq 0.016$) and up to $1000$ actions on idf 2023, and the two are not significantly different at $2000$ actions. Consequently, the frequency ranking requires $2000$ actions to reach the score of \agCover{250} on WCCI 2022, and on idf 2023 no frequency-based catalogue reaches the score of \agCover{60}.

To identify which part of the objective of Eq.~\eqref{eq:cover} is responsible for the advantage, Table~\ref{tab:ablation} compares the full objective on idf 2023 with the maximum coverage ($\lambda = (1)$, which ends after $534$ actions), the objective without the quality term, and the quality term alone. Only at $N = 60$ are two reduced objectives significantly lower, the one without the quality term and the quality term alone. From $120$ actions on, no variant is significantly different from the full objective. However, every variant outperforms the frequency-based catalogue of the same size from $60$ to $250$ actions (all $p < 0.001$).

Crediting every resolving action instead of only the best one does not explain the advantage either. If the actions are ranked independently (\agResolve{N} and \agSoft{N}, Sec.~\ref{ssec:cover}), the catalogues score far below the cover-based catalogue at $N = 60$ and $250$ on both grids (all $p < 0.001$) and in seven of eight cases also below the frequency-based catalogue. \agResolve{N} uses the same criterion as the maximum coverage, but scores $30.40 \pm 3.15$ lower than it on idf 2023, since its actions largely resolve the same states. The advantage of the cover thus stems from the joint selection, not from crediting more actions per state.

The agents also differ in how often they change the topology. \agCover{250} changes it in $7.6$ / $10.5$ time steps per day, i.e., in about $3$ / $4\%$ of all time steps, and about $40\%$ of these changes are reversions to the base topology. Small cover-based catalogues switch less often than frequency-based ones. Over the time steps that both agents operated, averaged over the episodes, \agCover{60} changes the topology in $8.6$ / $12.3$ time steps per day, compared to $13.2$ / $20.2$ for \agFreq{60}, and keeps fewer substations away from the base topology (all $p < 0.001$). At $1000$ actions, the two are not significantly different, and the pair search of Sec.~\ref{ssec:res_pairs} does not increase the switching effort.

\subsection{Line-Wise Decomposition and Cost} \label{ssec:res_line}
Decomposing the catalogue by line reduces the number of simulations by an order of magnitude without a significant loss. \agLineCover{30+10} is not significantly different from \agCover{1000} ($-0.14 \pm 0.71$ / $+0.98 \pm 1.70$) and requires $41$ instead of $1008$ simulations and $1.4$ instead of $38.5$\,s per decision on WCCI 2022 (idf 2023: $45$ instead of $1114$ and $1.9$ instead of $50.1$\,s). Larger line catalogues bring no further gain, and on idf 2023 \agLineCover{100} even scores below \agCover{1000} ($-2.79 \pm 1.38$, $p = 0.043$). Ten actions per line are already enough: \agLineCover{10} is not significantly different from \agLineCover{20+10} with only $12$ / $13$ simulations per decision. At a similar cost, \agLineCover{30+10} outperforms \agCover{60} on WCCI 2022 ($+3.58 \pm 1.01$, $p < 0.001$), whereas on idf 2023 \agCover{60} remains above all line-wise catalogues (e.g., \agLineCover{20+10}: $-2.63 \pm 1.23$, $p = 0.033$).

The decomposition and the cover complement each other. With $30$ actions per line, \agLineCover{30+10} outperforms \agLineFreq{30+10} by $3.40 \pm 1.27$ / $9.19 \pm 2.15$ (Holm-adjusted $p = 0.015$ / $p < 0.001$). With $100$ actions per line, the two are not significantly different, presumably because both catalogues then contain most of the relevant actions of a line.

\subsection{Pair Search} \label{ssec:res_pairs}
The pair search increases the mean score of all $14$ catalogues to which we applied it (arrows in Fig.~\ref{fig:frontier}), by $+0.33$ to $+2.24$ on WCCI 2022 and by $+0.83$ to $+2.51$ on idf 2023. After the Holm adjustment over the seven catalogues of each grid, the gain is significant for \agCover{250}, \agCover{1000}, and \agLineCover{100} on WCCI 2022 and for \agCover{60} and \agLineCover{30+10} on idf 2023. Since the agent with pair search also selects by the key of Eq.~\eqref{eq:key} when the search is triggered (Sec.~\ref{ssec:pairs}), these gains include the effect of the key on these decisions. To separate the two, a control on \agCover{250} and \agLineCover{30+10} is triggered in the same way and selects by the key among the \textit{DoNothing} action and the single actions, but never considers a pair. On idf 2023, the key alone does not improve the score ($+0.36 \pm 0.57$, pooled over both catalogues), whereas the pairs add $+2.06 \pm 0.63$ ($p = 0.001$). On WCCI 2022, the key alone accounts for about half of the gain ($+1.05 \pm 0.37$, $p = 0.005$, compared to $+1.02 \pm 0.47$, $p = 0.032$, for the pairs), although the split differs between the two catalogues.

Since the pair search verifies at most $10$ pairs and is only triggered if no single action resolves the overload, the average number of simulations per decision changes by only $-14.8$ to $+6.4$ (Table~\ref{tab:agents}). The change can be negative, since the agents visit different grid states. On WCCI 2022, pairs are verified in $7.7$ to $8.5\%$ of all decisions. On these decisions, the pair search adds two simulations per verified pair and, for line-wise catalogues, the catalogues of the other overloaded lines, e.g., $89$ simulations on average for \agLineCover{30+10}\agPairs{}, compared to $39$ on its other decisions.

Combining both contributions, \agCover{250}\agPairs{} achieves the highest mean score of all agents on WCCI 2022, and on idf 2023 it is not significantly different from \agCover{60}\agPairs{}, which achieves the highest mean score there. It outperforms the exhaustive search of \agFreq{2000} by $2.12 \pm 0.78$ / $11.45 \pm 2.21$ (Holm-adjusted $p = 0.006$ / $p < 0.001$) with about one eighth of its simulations and one tenth of its computation time per decision, and on WCCI 2022 also \agBaseline{} ($+3.46 \pm 1.01$, $p = 0.001$). It is not significantly different from \agCover{1000}\agPairs{} and \agLineCover{30+10}\agPairs{}, the latter with $43$ simulations per decision. The dashed line in Fig.~\ref{fig:frontier} marks the Pareto front, i.e., the agents that no other agent shown exceeds in mean score with at most as many simulations per decision. On both grids, it consists of line-wise catalogues with and without pair search and ends with a cover-based catalogue with pair search, \agCover{250}\agPairs{} / \agCover{60}\agPairs{}, although neighbouring agents on the front are often not significantly different. No frequency-based catalogue and no DC screening of the full action space lies on it, whereas the DC screening within a catalogue (Table~\ref{tab:agents}, not shown) extends it to fewer simulations.

Although the weighted estimate is more accurate than the plain sum for active power flows \cite{marot2026superposition}, it barely changes the score of \agLineCover{30+10}\agPairs{} and \agLineCover{100}\agPairs{} ($+0.08$ to $+0.63$). Only the difference of $+0.63 \pm 0.27$ for \agLineCover{30+10}\agPairs{} on idf 2023 is significant after the Holm adjustment ($p = 0.035$). Possibly, moderate ranking errors do not matter, as the $10$ best pairs are verified anyway.

\subsection{DC Screening of the Full Action Space} \label{ssec:res_dc}
\begin{table}[b]
    \centering
    \caption{Objective of the cover on idf 2023. Mean score with the full objective of Eq.~\eqref{eq:cover}, the maximum coverage, without and only with the quality term, of the independent rankings, and of \agFreq{N}. $^{*}$: significant difference to the full objective (Holm over all $15$ differences).}
    \label{tab:ablation}
    \footnotesize
    \setlength{\tabcolsep}{3pt}
    \begin{tabular}{@{}r rrrr rr r@{}}
        \toprule
        & \multicolumn{4}{c}{Cover objective} & \multicolumn{2}{c}{Independent} & \\
        \cmidrule(lr){2-5} \cmidrule(lr){6-7}
        $N$ & Full & Coverage & No qual. & Quality & \agResolve{N} & \agSoft{N} & \agFreq{N} \\
        \midrule
        60 & 60.45 & 57.01 & 50.19$^{*}$ & 56.15$^{*}$ & 26.80$^{*}$ & 12.21$^{*}$ & 24.03 \\
120 & 55.26 & 58.07 & 56.51 & 54.79 & -- & -- & 44.53 \\
250 & 58.39 & 56.63 & 58.12 & 57.33 & 26.04$^{*}$ & 34.55$^{*}$ & 49.24 \\
1000 & 55.23 & -- & 54.01 & 53.13 & -- & -- & 50.33 \\
 
        \bottomrule
    \end{tabular}
\end{table}

Screening the full action space with the DC approximation and verifying the best $k$ actions in AC results in clearly lower scores than a catalogue with the same number of AC simulations, and verifying more than $50$ candidates does not increase the score (Table~\ref{tab:agents}). With about $250$ AC simulations each, \agFullDC{250} scores $4.78 \pm 1.37$ / $10.84 \pm 1.92$ below \agCover{250} (both $p < 0.001$) and requires more than twice the computation time (Table~\ref{tab:agents}), which the DC screening dominates in our implementation. The estimate itself is close to AC: on $985$ randomly drawn states of the WCCI 2022 dataset, the AC-corrected estimate of Sec.~\ref{ssec:dc} misestimates the maximum loading of an action by a median of $0.014$, compared to $0.062$ for the pure DC power flow, and an action within $0.005$ of the best AC action is among the $50$ best candidates in $84\%$ of these states. The accuracy of the estimate therefore does not explain the gap. Instead, the screening can select any of the more than $72\,000$ actions, including actions that are best for the next time step but rarely useful otherwise, as the larger catalogues on idf 2023 (Sec.~\ref{ssec:res_larger}). This suggests that a catalogue also restricts the agent to actions that proved useful in many grid states.

Within a catalogue, in contrast, the DC screening can reduce the cost further, but its loss depends on the grid. On WCCI 2022, \agCatDC{\agCover{250}}{10} is not significantly different from \agCover{250} ($-0.47 \pm 0.93$) with $12$ instead of $253$ simulations and $0.38$ instead of $9.0$\,s per decision. On idf 2023, it loses more ($-3.56 \pm 2.01$, $p = 0.076$), and within \agCover{1000} significantly ($-3.06 \pm 0.73$, $p < 0.001$). Within \agLineCover{100}, screening the top $5$ or $10$ actions is not significantly different from the exhaustive search on both grids.

\subsection{Larger Catalogues on idf 2023} \label{ssec:res_larger}
On idf 2023, larger catalogues score lower: \agCover{1000} and \agCover{2000} are $3.16 \pm 0.99$ and $7.77 \pm 2.04$ below \agCover{250}, and the line-wise catalogues show the same tendency, whereas on WCCI 2022 the three are not significantly different. In exact replays of the stored episodes, the action selected from a larger catalogue is only slightly more optimistic: it keeps about two thirds of its simulated advantage in the real next time step. If every simulation is replaced by the true next time step, including the opponent, the gap in survival between \agCover{1000} and \agCover{60} shrinks only from $-5.96 \pm 2.29$ to $-3.58 \pm 1.90$ percentage points (10 seeds, not significant). This is consistent with the myopia of the one-step greedy selection: a larger catalogue offers more actions that are best for the next time step, but not necessarily for the rest of the episode. This is in line with \cite{hassouna2025_soft,dejong2027gnn}, where learned agents outperformed the greedy experts they were trained on. Larger catalogues also drift further from the base topology ($+0.58 \pm 0.15$ substations for \agCover{2000} vs.\ \agCover{60}), which may contribute as well.

\section{Discussion and Limitations} \label{sec:discussion}
With cover-based and line-wise catalogues, the cost of a decision decreases from more than a minute for \agFreq{2000} to a few seconds without a significantly lower score. The operator also needs time to check a recommendation \cite{bessa2026holistic}: in $95\%$ of the decisions, \agLineCover{30+10} requires at most $2.2$ / $3.3$\,s and \agCover{250} $14$ / $22$\,s, compared to $133$ / $180$\,s for \agFreq{2000}.

In real-time operation, a DC screening of the full action space is no substitute for a catalogue, although its estimate is close to AC. This does not concern DC screening in operational planning, where more time is available and a shortlist is validated in AC \cite{viebahn2024gridoptions,westerbeck2026mapelites}. Faster solvers of the same estimate \cite{vandijk2024bussplit,vandijk2024unified,westerbeck2025accelerated} would reduce its computation time, but verifying up to $250$ candidates did not close the gap.

Our study has several limitations. First, both test systems are synthetic grids based on the IEEE 118-bus topology, and we only consider topology actions, without redispatch, curtailment, or storage. Second, we do not provide an N-1 assessment, which a \gls{tso} is obliged to perform: the agents act correctively after the outages caused by the opponent, but do not check whether the grid would withstand the outage of every other line. The test grids themselves do not fulfil this criterion, since the outage of eight / nine lines always disconnects loads or generators, and the outage of others causes overloads even at low loading. Whether a catalogue has to be constructed differently for N-1 secure operation remains open. Third, Grid2Op computes a sequence of quasi-static AC power flows, without dynamics, voltage limits, or the switching sequence within a substation, and the early end of an episode is a simplified model of a blackout. Most early ends follow attacks. Some of them cannot be prevented by topology control at all, e.g., an attack on the line between substations $21$ and $22$ of WCCI 2022 leaves several loads supplied from substation $18$ only, which causes a cascade within three time steps \cite{lehna2026fault}. Even the best agents therefore complete only about a third of the WCCI 2022 episodes, compared to about two thirds on idf 2023, whose thermal limits are $28\%$ higher in sum.
Fourth, all agents select their actions greedily for the next time step, which is consistent with the lower scores of larger catalogues on idf 2023 (Sec.~\ref{ssec:res_larger}). Without a time horizon, an agent may also switch more often than necessary. We report this effort (Sec.~\ref{ssec:res_cover}) but do not limit it. A selection that accounts for the following time steps, e.g., by \gls{rl} or a lookahead search, may exploit a catalogue better. Fifth, the catalogues require about $4.3$ and $2.3$ billion AC simulations, a one-time effort. On idf 2023, covers from $5\%$ and $10\%$ of the training scenarios score $6$ to $8$ points lower, but at $N = 60$ they outperform the frequency-based catalogue of the same size from all data by over $28$ points.

\section{Conclusion} \label{sec:conclusion}
In this paper, we studied the construction of remedial-action catalogues for real-time topology control on two benchmark grids based on the IEEE 118-bus system. How the actions of a catalogue are selected proved as important as how many it contains. A cover-based catalogue of $250$ actions reaches or exceeds the score of a frequency-based catalogue of $2000$ actions, a line-wise decomposition reduces the AC simulations per decision by more than an order of magnitude without a significant loss, and a pair search increases the score of every catalogue, whereas a DC screening of the full action space is no substitute for a catalogue. For other grids, our results suggest a cover-based catalogue with pair search, and a line-wise catalogue where the time per decision is critical. In future work, we will use the catalogues as action spaces for \gls{gnn}-based agents, which could rank the actions of a catalogue so that only a few have to be verified in AC and, trained by \gls{rl}, account for longer horizons. We will also examine how the data required to construct a catalogue can be reduced.

\section*{Acknowledgment}
Claude Opus 5.5 was used to assist with writing and figure preparation. The authors verified all content and take full responsibility for it.

\bibliographystyle{IEEEtran}
\bibliography{references}

\end{document}